\documentclass[11pt, a4paper]{article}
\usepackage[a4paper, margin=2.5cm]{geometry}

\usepackage[english]{babel}
\usepackage{graphicx}
\usepackage{amsmath}	
\usepackage{amssymb}
\usepackage[unicode, pdftex]{hyperref}
\usepackage{subcaption}
\usepackage{xcolor}
\usepackage{txfonts}
\title{\textbf{On the Position of Radio Pulsars with High-Energy Emission in the $\dot{P}$--$P$ Diagram and Their Evolution}}
\author{I. F. Malov\thanks{E-mail: \texttt{malov@prao.ru}}\;, M. A. Timirkeeva \\ \small\textit{P. N. Lebedev Physical Institute of the Russian Academy of Sciences (LPI), Moscow, Russia}}
\date{}

\begin{document}
	
	\maketitle
	
	\begin{abstract}
		The positions of radio pulsars with detected high-energy emission in the $\dot{P}$--$P$ diagram have been analyzed. With the exception of seven objects exhibiting presumably anomalous evolutionary behavior, all pulsars in the sample lie above the death line calculated for gamma-ray pulsars. It is shown that the rotational spin-down of pulsars with periods $30\,\mathrm{ms} < P < 100\,\mathrm{ms}$ can be described within the conventional magnetic dipole radiation model. To explain the spin-down of millisecond and long-period pulsars, ohmic losses associated with electromagnetic fields and currents in the neutron star magnetosphere must be taken into account.
		
		\vspace{0.5em}
	\end{abstract}
	
	\section{Introduction}
	
	Throughout the entire period of pulsar research and up to the present day, there has been an ongoing search for mechanisms of X-ray and gamma-ray emission from known radio pulsars that would most adequately describe the observed characteristics of such radiation in sources detected by space observatories such as Fermi, Chandra, and others. To solve this problem, processes occurring near the surface of the central neutron star (Kontorovich and Flanchik 2008), at the boundary between open and closed magnetic field lines (Muslimov and Harding 2003, 2004), at the periphery of the magnetosphere near the light cylinder (Takata et al. 2016), and even beyond the magnetosphere (Arka and Dubus 2013) have been proposed. Pierbattista et al. (2012) discuss the capabilities of each of these models.
	
	In our studies (Malov and Timirkeeva 2015, 2019), arguments were presented in favor of localizing the sources of nonthermal high-energy emission of radio pulsars at the periphery of the magnetosphere near the light cylinder. Therefore, we restrict ourselves here to considering specifically this latter possibility. An analysis of the processes operating in the outer gap (see Wang and Hirotani 2011) made it possible to determine the death line for gamma-ray pulsars:
	\begin{equation} \label{eq1}
		\lg \dot{P} = \max\left(-13.49 + 3.67 \lg P,\; -14.15 + 2.83 \lg P \right).
	\end{equation}
	In the present study, we use a sample of radio pulsars from the ATNF Pulsar Catalogue (Manchester et al. 2005\footnote{\url{https://www.atnf.csiro.au/people/pulsar/psrcat/}}) with detected nonthermal high-energy emission in the X-ray and gamma-ray ranges (High Energy pulsars; $N = 249$ objects with measured values of $P$ and $\dot{P} > 0$), the main fraction of which consists of gamma-ray pulsars from the third Fermi-LAT catalogue (Smith et al. 2023).
	
	\section{Position of Radio Pulsars with High-Energy Emission in the $\dot{P}$--$P$ Diagram}
	
\begin{figure}[t]
	\centering
	\includegraphics[width=0.6\columnwidth]{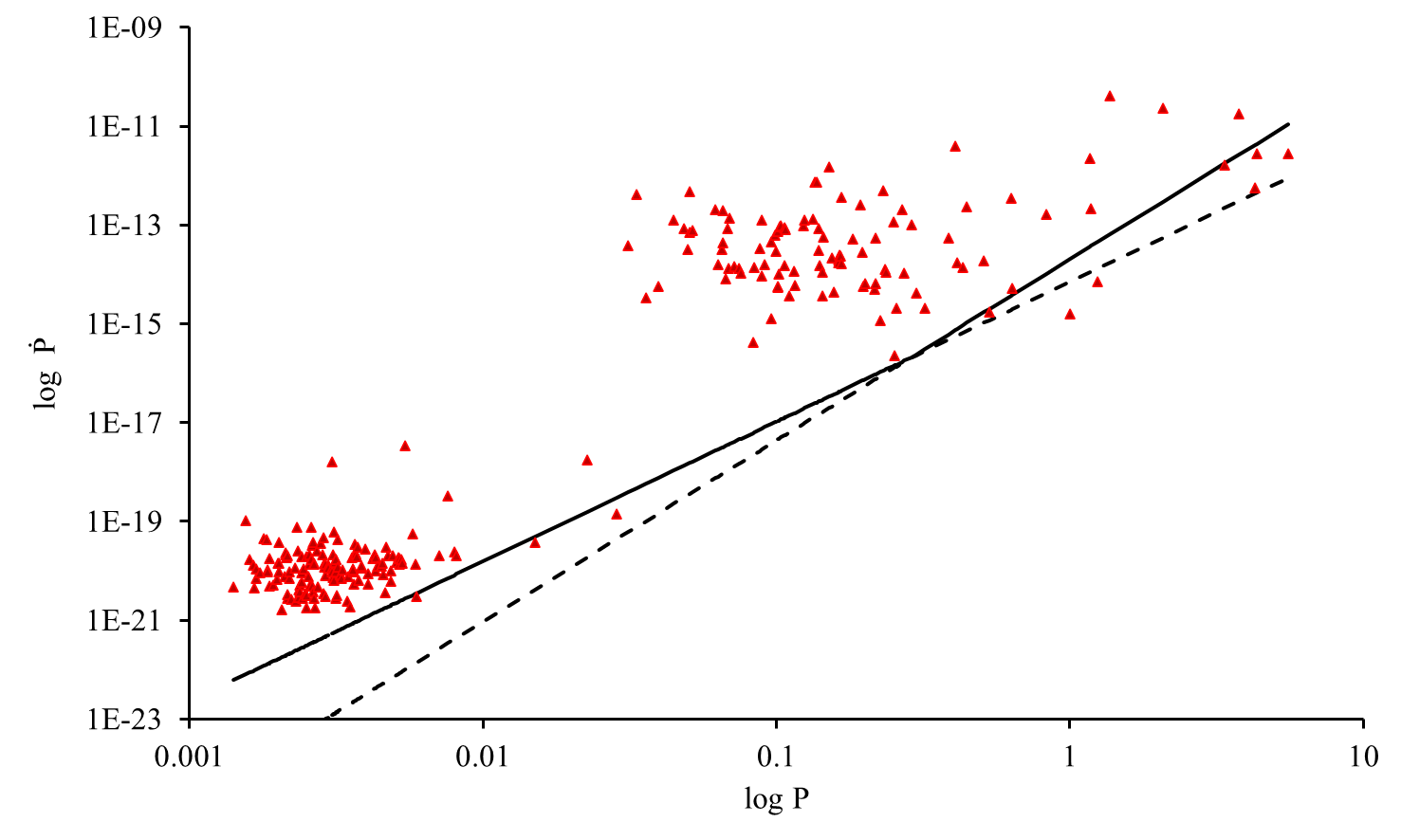}
	\caption{Positions of radio pulsars with high-energy emission relative to the death line.}\label{fig1}
\end{figure}

	Figure~\ref{fig1} shows the $\dot{P}$--$P$ diagram, including the death line (Eq.~\ref{eq1}) and radio pulsars with detected high-energy emission and measured values of the period derivative $\dot{P}$. The main part of this sample consists of gamma-ray pulsars included in the third Fermi-LAT catalogue (Smith et al. 2023). This figure shows that only six pulsars with periods $P > 1$~s and one object with $P = 0.5$~s lie below the death line (see Table~\ref{tab1}).
	
	\begin{table}[htbp]
		\centering
		\caption{Radio pulsars with high-energy emission located below the death line (\ref{eq1}). Parameters are taken from the ATNF catalogue of Manchester et al. (2005).}
		\label{tab1}
		\small
		\begin{tabular}{r l c c c l l c c c}
			
			No. & PSR J & $P$ & $\dot{P}$ & Dist & Type & Age & $B_s$ & $\dot{E}$ \\
			& & (s) & & (kpc) & & (yr) & (G) & ($\mathrm{erg~s^{-1}}$) \\
			
			1 & J0630$-$2834 & 1.24 & $7.12 \times 10^{-15}$ & 0.320 & HE & $2.77 \times 10^6$ & $3.01 \times 10^{12}$ & $1.46 \times 10^{32}$ \\
			2 & J0826+2637   & 0.53 & $1.71 \times 10^{-15}$ & 0.500 & HE & $4.92 \times 10^6$ & $9.64 \times 10^{11}$ & $4.52 \times 10^{32}$ \\
			3 & J1622$-$4950 & 4.33 & $2.78 \times 10^{-12}$ & 5.571 & AXP, HE & $2.47 \times 10^4$ & $1.11 \times 10^{14}$ & $1.35 \times 10^{33}$ \\
			4 & J1718$-$3718 & 3.38 & $1.61 \times 10^{-12}$ & 3.918 & HE & $3.32 \times 10^4$ & $7.47 \times 10^{13}$ & $1.65 \times 10^{33}$ \\
			5 & J1721$-$1936 & 1.00 & $1.62 \times 10^{-15}$ & 3.600 & HE & $9.80 \times 10^6$ & $1.29 \times 10^{12}$ & $6.3 \times 10^{31}$ \\
			6 & J1809$-$1943 & 5.54 & $2.83 \times 10^{-12}$ & 3.600 & AXP, HE & $3.10 \times 10^4$ & $1.27 \times 10^{14}$ & $6.56 \times 10^{32}$ \\
			7 & J1819$-$1458 & 4.26 & $5.63 \times 10^{-13}$ & 3.301 & RRAT, HE & $1.20 \times 10^5$ & $4.96 \times 10^{13}$ & $2.87 \times 10^{32}$ \\
			
		\end{tabular}
	\end{table}
	
	The pulsar J0630$-$2834 ($P = 1.2$~s) is located near a supernova remnant in the constellation Antlia (Tetzlaff et al. 2013), while J0826+2637, a young pulsar ($P = 0.5$~s), escaped from the stellar cluster Stock~7 (Tetzlaff et al. 2014). Of the remaining five objects, two --- J1622$-$4950 and J1809$-$1943 --- belong to magnetars, while J1718$-$3718 also possesses a very strong magnetic field ($B_s = 7.4 \times 10^{13}$~G). These three sources have characteristic ages of the order of tens of thousands of years ($\tau = 2.47 \times 10^4$, $3.10 \times 10^4$, and $3.32 \times 10^4$~years). The pulsar J1721$-$1936 is located in the globular cluster NGC~6342. Pulsar J1819$-$1458, with a strong magnetic field ($B_s = 4.96 \times 10^{13}$~G) and a small age ($\tau = 1.2 \times 10^5$~years), belongs to the RRAT class.
	
	This analysis suggests that all seven objects exhibit peculiarities presumably associated with their individual evolutionary histories (magnetars, RRATs, pulsars in clusters), and separate death lines should be constructed for them. The remaining ``normal'' pulsars are located above the death line.
	
\section{Evolution of Radio Pulsars with High-Energy Emission}
	
\begin{figure}[t]
	\begin{subfigure}{\columnwidth}
		\centering
		\includegraphics[width=0.55\columnwidth]{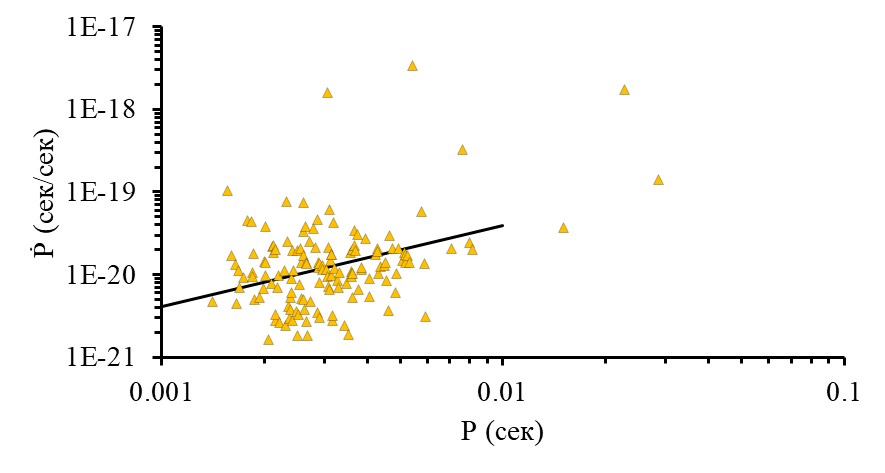}
		\caption{Millisecond pulsars ($P < 30$~ms)}
	\end{subfigure}
	\vfill
	\begin{subfigure}{\columnwidth}
		\centering
		\includegraphics[width=0.55\columnwidth]{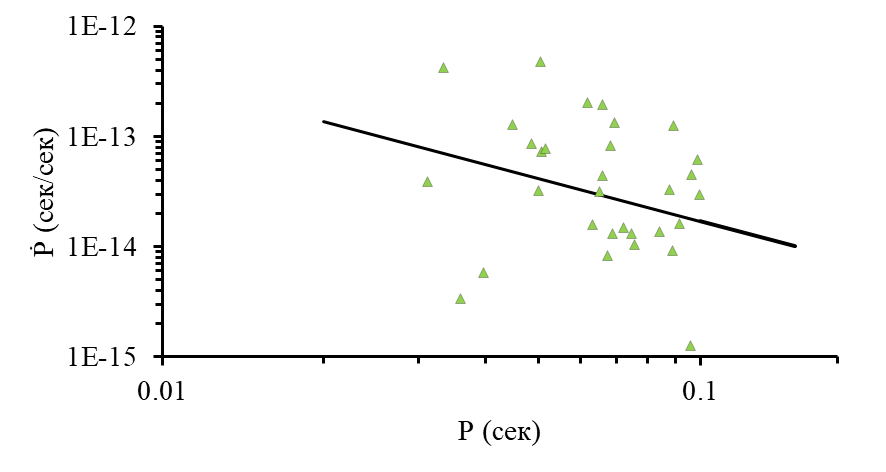}
		\caption{Pulsars with intermediate periods ($30\,\mathrm{ms} < P < 100$~ms)}
	\end{subfigure}
	\vfill
	\begin{subfigure}{\columnwidth}
		\centering
		\includegraphics[width=0.55\columnwidth]{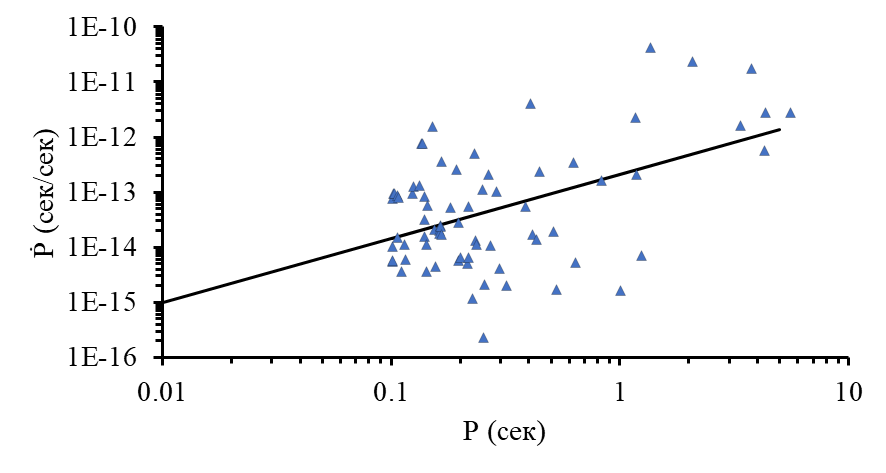}
		\caption{Long-period pulsars ($P > 100$~ms)}
	\end{subfigure}
	\caption{$\dot{P}$--$P$ diagrams for different groups of pulsars.}
	\label{fig2}
\end{figure}

	As a more detailed analysis of the $\dot{P}$--$P$ diagram shown in Fig.~\ref{fig1} has demonstrated, three distinct regions can be distinguished on it: $P < 30$~ms, $30\,\mathrm{ms} < P < 100\,\mathrm{ms}$, and $P > 100$~ms. Each of these regions is presented in Fig.~\ref{fig2} together with linear fits inscribed into the data points.

	The corresponding straight lines are described by the equations:
	
	For millisecond pulsars ($P < 30$~ms):
	\begin{equation}\label{eq2a}
		\lg \dot{P} = (0.99 \pm 0.20)\lg P - 17.42 \pm 0.51
	\end{equation}
	\hspace*{1cm} $R = 0.38$, $p < 10^{-4}$, $N = 144$,
	
	For pulsars with intermediate periods ($30\,\mathrm{ms} < P < 100\,\mathrm{ms}$):
	\begin{equation}\label{eq2b}
		\lg \dot{P} = (-1.30 \pm 0.84)\lg P - 15.07 \pm 1.01,
	\end{equation}
	\hspace*{1cm} $R = -0.27$, $p \simeq 13\%$, $N = 32$,
	
	For long-period pulsars ($P > 100$~ms):
	\begin{equation}\label{eq2c}
		\lg \dot{P} = (1.33 \pm 0.32)\lg P - 12.69 \pm 0.19,
	\end{equation}
	\hspace*{1cm} $R = 0.49$, $p < 10^{-5}$, $N = 73$,
	
	\noindent Here, $R$ denotes the correlation coefficient, $p$ is the probability that the observed distribution is due to chance, and $N$ is the number of objects in the sample.
	
	It turns out that Eqs.~(\ref{eq2a}) and (\ref{eq2c}) can be approximated by the relationship $\dot{P} \propto P$, whereas Eq.~(\ref{eq2b}) can be approximated as $\dot{P} \propto 1/P$. The latter relationship corresponds to the standard magnetic dipole approximation traditionally used when estimating magnetic fields and ages of pulsars in observational catalogues (in particular, in the ATNF catalogue).
	
	The corresponding relationship for this mechanism has the form:
	\begin{equation}\label{eq5}
		\dot{P} = \frac{8\pi^2 R_*^6 B^2 \sin^2\beta}{3 I c^3 P}.
	\end{equation}

	As for Eqs.~(\ref{eq2a}) and (\ref{eq2c}), they are realized when taking into account the currents and fields in the pulsar magnetosphere (de Jager and Nel 1988). In this case, the rate of rotational energy loss is described by the equality:
	\begin{equation}\label{eq6}
		I \Omega \dot{\Omega} = -\frac{k R_*^5 B^2 \Omega^2}{c^2}.
	\end{equation}
	From this equality it follows that:
	\begin{equation}\label{eq7}
		\dot{P} = \frac{k R_*^5 B^2 P}{I c^2}.
	\end{equation}
	In Eqs.~(\ref{eq6}) and (\ref{eq7}), the coefficient $k$ has the dimension of $\mathrm{s}^{-1}$ (de Jager and Nel 1988), and the coefficient $k$ is assumed to be constant ($k < 1$). Comparing the numerical values of the coefficients in expressions (\ref{eq2a}), (\ref{eq2c}), and (\ref{eq7}), one can compare the required mean values of the magnetic field $B$ necessary to reconcile the observed and theoretical quantities.
	
	Substituting the standard neutron star parameters $R_* = 10^6$~cm and $I = 10^{45}\text{ g cm}^2$ into Eq.~(\ref{eq7}) and setting $k = 1\ \mathrm{s}^{-1}$, we obtain
	\begin{equation}
		\dot{P} = 10^{-12} B_{12}^{2}\, P,
		\label{eq8}
	\end{equation}
	whereas from Eqs.~(\ref{eq2a}) and (\ref{eq2c}) we have, respectively,
	\begin{equation}
		\dot{P} = 10^{-17.4} P
		\qquad \text{and} \qquad
		\dot{P} = 10^{-12.7} P.
		\label{eq9}
	\end{equation}
	A comparison of expressions (\ref{eq8}) and (\ref{eq9}) requires the values of the mean magnetic fields in these two populations to be $\langle B \rangle = 1.7 \times 10^9$~G and $\langle B \rangle = 4.5 \times 10^{11}$~G.
	
	Let us now consider the magnetic fields of the corresponding samples according to the ATNF catalogue. For millisecond ($P < 30$~ms) radio pulsars with detected high-energy emission, the mean value of $B_s$ is $2 \times 10^8$~G, while for the sample with $P > 100$~ms, $\langle B_s \rangle = 4.8 \times 10^{12}$~G. We see that substantial differences in magnetic fields are indeed observed in these two populations. As for the quantitative differences, it should be taken into account that the magnetic fields in the ATNF catalogue were calculated within the framework of the magnetic dipole braking model, while magnetars make a significant contribution to the value of $\langle B_s \rangle$ for long-period pulsars.
	
	For the population described by Eq.~(\ref{eq2b}),
	\begin{equation}
		\dot{P} = 10^{-15}\, \frac{B_{12}^{2}\sin^{2}\beta}{P},
		\label{eq:10}
	\end{equation}
	agreement with the magnetic dipole model is possible at $\langle B \sin\beta \rangle = 5.6 \times 10^{11}$~G. The mean value of the magnetic field for this population according to the ATNF catalogue is $10^{12}$~G. Taking into account the approximation of Eq.~(\ref{eq2b}) by the relationship $\dot{P} \propto 1/P$, the mean values given above for this sample can be considered close to each other. This is explained by the fact that both values were obtained within the framework of the magnetic dipole radiation model.
	
	The use of relationships derived within the magnetic dipole model to estimate the magnetic fields of pulsars with other braking mechanisms is incorrect. In particular, in the case of ohmic rotational braking by currents in the neutron star magnetosphere, Eq.~(\ref{eq7}) must be used. Calculating the ``correct'' values of the magnetic induction at the neutron star surface for such objects is the subject of a separate study.
	
	\section{Analysis of Distributions}
	
\begin{figure}[!t]
		\begin{subfigure}{\columnwidth}
			\centering
			\includegraphics[width=0.55\columnwidth]{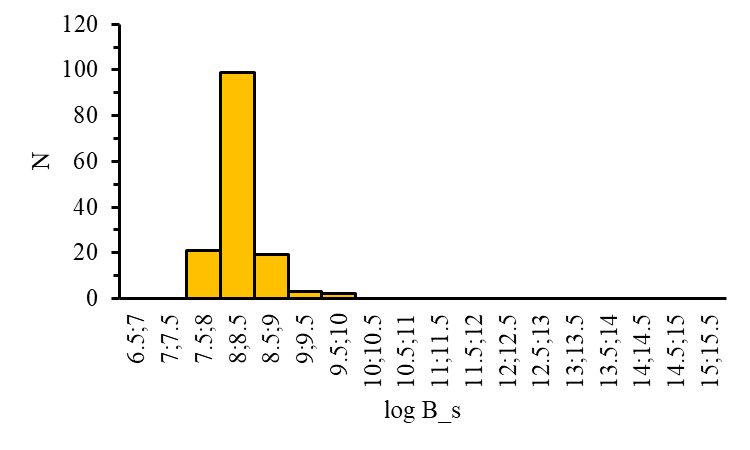}
			\caption{Millisecond pulsars ($P < 30$~ms)}
		\end{subfigure}
		\vfill
		\begin{subfigure}{\columnwidth}
			\centering
			\includegraphics[width=0.55\columnwidth]{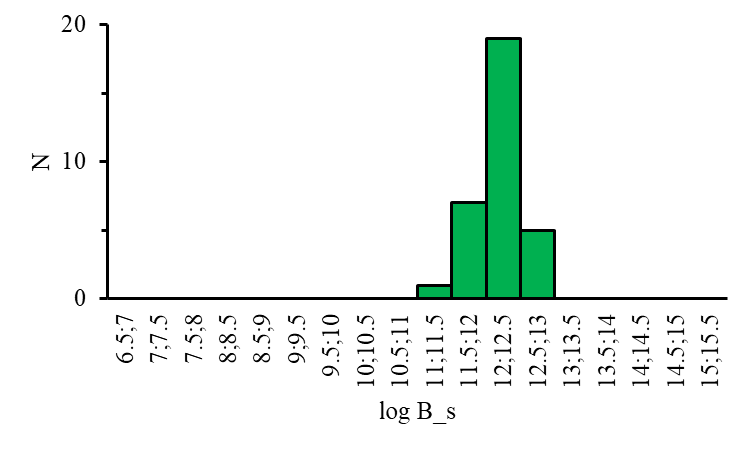}
			\caption{Pulsars with intermediate periods ($30\,\mathrm{ms} < P < 100$~ms)}
		\end{subfigure}
		\vfill
		\begin{subfigure}{\columnwidth}
			\centering
			\includegraphics[width=0.55\columnwidth]{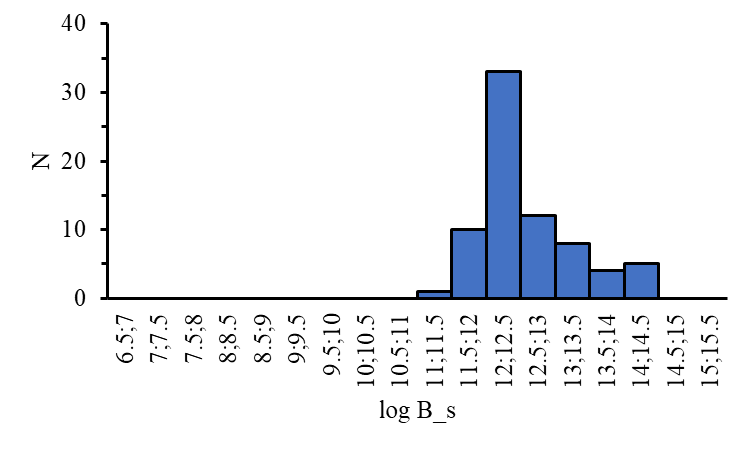}
			\caption{Long-period pulsars ($P > 100$~ms)}
		\end{subfigure}
		\caption{Distribution of surface magnetic fields for 3 groups of pulsars.}
		\label{fig3}
	\end{figure}

	To investigate the identified subpopulations in greater detail, we performed a statistical analysis of the distributions of the surface magnetic field induction $B_s$. An analysis of the histograms on a logarithmic scale (see Fig.~\ref{fig3}) revealed a pronounced bimodality of the overall sample with a clear separation. The left-hand part of Fig.~\ref{fig3}a represents the population of millisecond pulsars with $\langle \log B_s \rangle = 8.31$. The right-hand part contains only long-period pulsars with $\langle \log B_s \rangle = 12.15$ (Fig.~\ref{fig3}b) and $12.57$ (Fig.~\ref{fig3}c).
	
	This result is physically justified and reflects the evolutionary status of millisecond pulsars, which possess a substantially weakened magnetic field. Since an overlap of two pulsar groups takes place, this is of particular interest. It is necessary to compare the magnetic fields of the second ($30\,\mathrm{ms} < P < 100\,\mathrm{ms}$) and third ($P > 100\,\mathrm{ms}$) groups.

\begin{figure}[htbp]
	\centering
	\includegraphics[width=0.6\columnwidth]{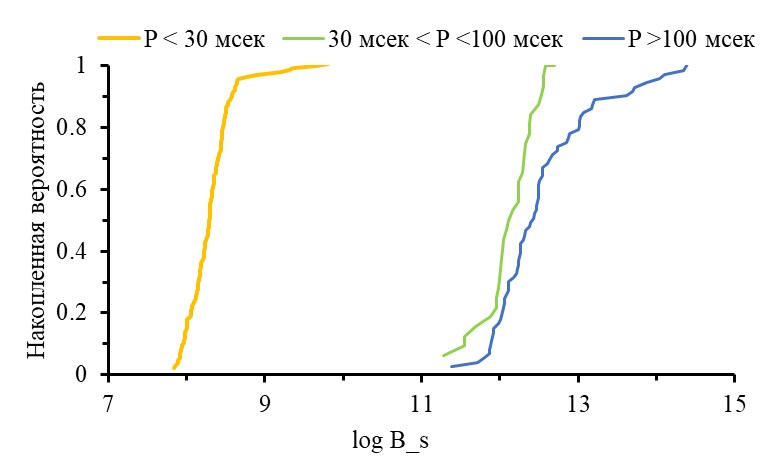}
	\caption{Cumulative distribution functions of surface magnetic fields for 3 groups of pulsars.}
	\label{fig4}
\end{figure}

	To test the hypothesis of homogeneity of our samples within the considered period ranges, we constructed empirical cumulative distribution functions (ECDFs) for the magnetic fields (Fig.~\ref{fig4}) and applied the Kolmogorov--Smirnov and Anderson--Darling tests.
	
	Of greatest interest is the comparison of the magnetic fields of pulsars with intermediate ($30\,\mathrm{ms} < P < 100\,\mathrm{ms}$) and long ($P > 100\,\mathrm{ms}$) periods. The Kolmogorov--Smirnov test detects a significant discrepancy between them: the maximum difference between the cumulative probabilities reaches $D_{\max} \approx 0.30$, with a quantile $\lambda = 1.40$ at an achieved significance level of $p \sim 95\%$. This conclusion was independently verified by the multi-sample Anderson--Darling test, which is sensitive to deviations in the ``tails'' of distributions. The value of the Anderson--Darling statistic for this pair was $A^2 \approx 26.68$, which many times exceeds the critical threshold of $1.96$ for a significance level of $\alpha = 0.05$. This unequivocally indicates that the intermediate group is a statistically distinct sample shifted toward weaker fields relative to the main population of slow pulsars.
	
	The magnetic field distribution of millisecond pulsars does not overlap with the distributions for the second and third groups. As for pulsars with intermediate and long periods, their magnetic field distributions partially overlap; however, the Kolmogorov--Smirnov test detects a statistically significant difference. This means that pulsars with intermediate periods are not a random subsample of the main population of long-period objects, but possess a magnetic field distribution shifted toward smaller values.
	
	Thus, the statistical analysis performed confirms the validity of dividing radio pulsars with high-energy emission into three evolutionary branches. The boundaries $P = 30$~ms and $P = 100$~ms are not arbitrary, but reflect the formation of independent populations with different magnetic field parameters. The distinct nature of the transitional group ($30\,\mathrm{ms} < P < 100\,\mathrm{ms}$), whose evolution is described by the traditional magnetic dipole model, makes it possible to consider it as a separate class of sources in the $\dot{P}$--$P$ diagram. It should be noted that the difference between the magnetic fields of the second and third groups does not reduce to a simple shift along the death line, since at the boundary $P \approx 100$~ms the very sign of the slope of the dependence $\dot{P}(P)$ changes (from negative $\dot{P} \propto P^{-1.3}$ to positive $\dot{P} \propto P^{1.3}$), and pulsars of the intermediate group are located substantially above the death line.
	
	\section{Conclusions}
	
	\begin{enumerate}
		\item With the exception of 7 radio pulsars with peculiarities in their evolution, the remaining sources from the ATNF catalogue in which X-ray and gamma-ray emission has been detected are located in the $\dot{P}$--$P$ diagram above the death line. The values of pulsar periods $P$ and their derivatives $dP/dt$ have been measured with such accuracy that their errors in the $\dot{P}$--$P$ diagram turn out to be smaller than the sizes of the points themselves. Therefore, the conclusion regarding the position of the investigated pulsars in this diagram leaves no doubt.
		
		\item The observed distribution in the $\dot{P}$--$P$ diagram for millisecond ($P < 30$~ms) and long-period ($P > 100$~ms) objects obeys the statistical relationship $\dot{P} \propto P$, which is characteristic of the rotational braking of a neutron star when fields and currents in its magnetosphere are taken into account. The statistical relationship $\dot{P} \propto P^{-1}$ for pulsars with intermediate periods ($30\,\mathrm{ms} < P < 100$~ms) is consistent with the magnetic dipole braking model.
		
		\item For a fraction of objects, it is necessary to use models other than the magnetic dipole model adopted a priori in the ATNF catalogue.
	\end{enumerate}

\end{document}